\documentclass[preprint,11pt,letterpaper,authoryear,nopreprintline]{elsarticle}

\usepackage[margin=1in]{geometry}
\usepackage{lmodern}
\usepackage[protrusion=false]{microtype}
\usepackage{amsmath,amssymb,amsthm,mathtools}
\usepackage{booktabs,adjustbox,enumitem,placeins}
\usepackage{tikz}
\usepackage{caption}
\usepackage{xurl}
\usepackage[hidelinks]{hyperref}

\journal{arxiv}
\hypersetup{pdftitle={A sharp makespan bound for dense open shop schedules: 
Resolving the Chen--Strusevich conjecture},
 pdfauthor={Weitian Tong et al.},pdfsubject={Discrete optimization and scheduling},
 pdfkeywords={Scheduling, Open shop, Makespan, Dense schedules, Greedy algorithms}}

\setcitestyle{authoryear,round,semicolon,aysep={,},yysep={,}}
\makeatletter
\DeclareRobustCommand{\citejoin}{\ifNAT@swa\&\else and\fi}
\makeatother
\definecolor{ink}{RGB}{22,52,70}
\definecolor{sea}{RGB}{199,230,221}
\definecolor{sky}{RGB}{215,228,245}
\definecolor{ochre}{RGB}{250,219,166}
\newtheorem{theorem}{Theorem}
\newtheorem{lemma}{Lemma}
\newtheorem{corollary}{Corollary}
\newcommand{\Cmax}{C_{\max}}
\newcommand{\Copt}{C_{\max}^{*}}
\newcommand{\Mach}{\mathcal M}
\newcommand{\Jobs}{\mathcal J}
\newcommand{\mi}{\hat{\imath}}
\newcommand{\jo}{\hat{\jmath}}
\newcommand{\opp}{\overline K}
\newcommand{\slc}{\mathcal S}
\newcommand{\busy}{\operatorname{busy}}
\newcommand{\idle}{\operatorname{idle}}
\begin{document}
\begin{frontmatter}

\title{A sharp makespan bound for dense open shop schedules: Resolving the Chen--Strusevich conjecture}

\author[a]{Weitian Tong}
\ead{wtong.research@gmail.com}

\author[a]{Yao Xu}
\ead{yxu@georgiasouthern.edu}

\author[b]{Jianming Dong\corref{cor1}}
\ead{djm226@163.com}

\cortext[cor1]{Corresponding author.}

\affiliation[a]{
    organization={School of Computing, Georgia Southern University},
    city={Statesboro},
    state={GA},
    postcode={30448},
    country={USA}
}

\affiliation[b]{
    organization={School of Management and E-Business,
                  Contemporary Business and Trade Research Center,
                  Zhejiang Gongshang University},
    city={Hangzhou},
    state={Zhejiang},
    postcode={310018},
    country={China}
}

\begin{abstract}
We resolve a conjecture of Chen and Strusevich
(\emph{ORSA Journal on Computing}, 1993) by proving that the
exact worst-case approximation ratio of the greedy dense algorithm
for nonpreemptive open shop makespan minimization is $2-1/m$,
where $m$ is the number of machines and the number of jobs is
unrestricted. The classical analysis of the greedy algorithm,
described by B\'ar\'any and Fiala (\emph{Szigma}, 1982) and
subsequently studied by Shmoys, Stein, and Wein
(\emph{SIAM Journal on Computing}, 1994), gives an approximation
ratio of~$2$. Chen and Strusevich constructed instances attaining
$2-1/m$ and conjectured that this ratio is an upper bound for
every dense schedule. The conjecture was previously established
for $m\leq 9$ by Volchkova and Kotov (\emph{Informatika}, 2015).
Our result settles the conjecture for arbitrary $m$.
Our proof establishes the stronger, instance-dependent bound
$C_{\max}\leq 2\beta-\beta^2/P$, where $P$ is the total processing
time and $\beta$ is the maximum load of any machine or job.
We characterize all dense schedules attaining equality in this
bound and show that, for $m\geq 2$, the minimum number of jobs
required to attain the ratio $2-1/m$ is $m+1$.
For square instances with $m$ machines and $m$ jobs, we establish
a strictly smaller worst-case ratio for every $m\geq 2$ and prove
that its exact value is $2-1/(m-1)$ for $2\leq m\leq 9$.
\end{abstract}

\begin{keyword}
Scheduling \sep Open shop \sep Makespan \sep Dense schedules \sep Greedy algorithms 
\end{keyword}
\end{frontmatter}

\section{Introduction}\label{sec:intro}

In a nonpreemptive open shop, each job may visit its machines in
any order. A natural greedy rule starts an operation whenever
its machine and its job are both available. This rule produces
a \emph{dense schedule}, in which no operation waits while both
its machine and its job are idle. When several operations compete
for the same machine or job, the rule allows any choice among
them. We study the largest possible ratio of the resulting
\emph{makespan}, the completion time of the last operation,
to the optimal makespan.

\citet{BaranyFiala1982} described dense schedules and
credited Anna Racsm\'any with an additive bound on their makespan.
\citet{ShmoysSteinWein1994} adapted her argument to show that
the makespan of every dense schedule is at most twice the optimum.
Determining the exact worst-case ratio as a function of the
number of machines has been a longstanding open problem.

For each $m\ge2$, \citet{ChenStrusevich1993} constructed an
instance (refer to Figure~\ref{fig:dispatch}) 
with $m$ machines and $m+1$ jobs that admits a dense
schedule whose makespan is $2-1/m$ times the optimum. 
%
%
They conjectured that this ratio is an upper bound for every dense
schedule on $m$ machines, regardless of the number of jobs.
\citet{VolchkovaKotov2015} proved the conjecture for $m\le9$.
\citet{Woeginger2018} asked whether the bound
holds for arbitrary $m$. The question also appears in the surveys
of \citet{AhmadianKhatamiSalehipourCheng2021} and
\citet{Strusevich2022}.

We resolve the Chen--Strusevich conjecture for every $m$.
Our proof establishes a stronger, instance-dependent bound in
terms of the total processing time and the maximum load of a
machine or job. By characterizing the schedules that attain
equality in this bound, we determine the minimum number of jobs
required to attain the worst-case ratio. We also establish
sharper bounds when the numbers of machines and jobs coincide.

To state our results, let $\Mach$ and $\Jobs$ be disjoint sets
of $m\ge1$ machines and $n\ge1$ jobs, respectively. All machines
and jobs are available at time zero. For $i\in\Mach$ and
$j\in\Jobs$, let $p_{ij}\ge0$ be the processing time of job~$j$
on machine~$i$. A positive entry specifies an operation $O_{ij}$,
and a zero entry denotes an absent operation. A schedule assigns
each operation $O_{ij}$ a start time $s_{ij}\ge0$. Processing
occupies the entire interval $[s_{ij},s_{ij}+p_{ij})$.
Operations sharing a machine or a job must have disjoint
processing intervals. The objective is to minimize the makespan
$\Cmax$. We write $\Copt$ for the optimal makespan. In the
standard three-field notation, the problem is $O\|\Cmax$, or
$O_m\|\Cmax$ for fixed $m$
\citep{GrahamEtAl1979,Woeginger2018}.

The \emph{load} of machine~$i$ is
$L_i=\sum_{j\in\Jobs}p_{ij}$, and the \emph{load} of job~$j$
is $p_j=\sum_{i\in\Mach}p_{ij}$.
Let $P$ denote the total processing time, $\beta$ the maximum
load among all machines and jobs, and $q$ the smaller of the two
dimensions. Thus
\[
 P=\sum_{i\in\Mach}\sum_{j\in\Jobs}p_{ij},\qquad
 \beta=\max\bigl\{\max_{i\in\Mach}L_i,\max_{j\in\Jobs}p_j\bigr\},
 \qquad q=\min\{m,n\}.
\]
We assume $P>0$. Since the operations of any one machine or job
cannot overlap, $\beta\le\Copt$. Moreover,
$P=\sum_i L_i=\sum_j p_j$, so $\beta\le P\le q\beta$.
If preemption is allowed, the optimal makespan is exactly $\beta$
\citep{GonzalezSahni1976}. Hence $P/\beta$ is the average number
of operations in process in an optimal preemptive schedule.

Let $R_{m,n}$ be the supremum of $\Cmax/\Copt$ over all instances
with $m$ machines and $n$ jobs and all dense schedules for those
instances. For an unrestricted number of jobs, write
$R_m=\sup_{n\ge1}R_{m,n}$. Our main result bounds the makespan
of every dense schedule in terms of $P$ and $\beta$.

\begin{theorem}\label{thm:main}
Every dense schedule satisfies the \emph{workload inequality}
\begin{equation}\label{eq:work}
                 P(2\beta-\Cmax)\ge\beta^2 .
\end{equation}
Consequently,
\begin{equation}\label{eq:ratio}
 \frac{\Cmax}{\Copt}\le\frac{\Cmax}{\beta}
    \le 2-\frac{\beta}{P}\le 2-\frac1q\le 2-\frac1m .
\end{equation}
In particular, $R_m=2-1/m$ for every $m\ge1$, and
$R_{m,n}=2-1/q$ whenever $m\ne n$. Both ratios are attained
even if the greedy rule always starts the largest possible
number of operations simultaneously.
\end{theorem}

The instance-dependent bound $2-\beta/P$ improves on $2-1/q$
precisely when $P<q\beta$. For $m\le n$, this means that at
least one machine has load less than $\beta$. For $n\le m$,
the analogous condition applies to the jobs. The improvement
over the classical factor of two is strict for each fixed $m$,
although $R_m$ tends to two as $m$ increases.

For $m\ge2$, we show that $m+1$ is the minimum number of jobs
needed to attain $2-1/m$. For \emph{square instances}, where
$n=m$, we prove the stronger statement that $R_{m,m}<2-1/m$
for every $m\ge2$. We determine the exact value
$R_{m,m}=2-\frac{1}{m-1}$, $2\le m\le9$.
When all nonzero processing times are equal, the same expression
gives the exact worst-case ratio for square instances of every
order $m\ge2$.

Table~\ref{tab:comparison} compares our results with the known
bounds for an unrestricted number of jobs.

\begin{table}[!htb]
\centering
\caption{Worst-case makespan ratios for dense schedules on $m$
machines. The last row gives the instance-dependent bound.}
\label{tab:comparison}
\small
\begin{adjustbox}{max width=.6\linewidth}
\begin{tabular}{@{}lll@{}}
\toprule
Reference & Machines & Result\\
\midrule
\citet{ChenStrusevich1993}, construction
 & $m\ge2$ & $R_m\ge 2-1/m$\\
\midrule
\citet{ShmoysSteinWein1994}, \citet{Woeginger2018}
 & All $m$ & $R_m\le2$\\
\citet{ChenStrusevich1993}, \citet{Woeginger2018}
 & $m=2,3$ & $R_m\le2-1/m$\\
\citet{ChenYu2001}
 & $m=4$ & $R_m\le7/4$\\
Earlier results cited by \citet{ChenHuangMenTang2012}
 & $m=5,6$ & $R_m\le2-1/m$\\
\citet{ChenHuangMenTang2012}
 & $m=7,8$ & $R_m\le2-1/m$\\
\citet{VolchkovaKotov2015}
 & $m\le9$ & $R_m\le2-1/m$\\
\midrule
Theorem~\ref{thm:main}
 & All $m$ & $R_m=2-1/m$\\
Theorem~\ref{thm:main}, workload inequality
 & All $m$ & $\Cmax/\beta\le2-\beta/P$\\
\bottomrule
\end{tabular}
\end{adjustbox}
\end{table}

Theorem~\ref{thm:main} allows arbitrary choices among competing
operations. Restricting these choices can improve the guarantee.
For example, the worst-case ratio over all dense schedules on
three machines is $5/3$. \citet{ChenStrusevich1993} obtained a
$3/2$-approximation by selecting the better of a dense schedule
and a modified schedule. \citet{Strusevich1998} achieved the same
guarantee by imposing job priorities. \citet{Liaw1998} used dense
schedules to initialize an iterative improvement algorithm.
For the open shop problem more generally,
\citet{GonzalezSahni1976} gave a linear-time algorithm for two
machines and proved NP-hardness for three or more machines.
For fixed $m$, \citet{SevastianovWoeginger1998} obtained a
polynomial-time approximation scheme. When $m$ is part of the
input, approximation within a factor strictly below $5/4$ is
NP-hard \citep{WilliamsonEtAl1997}.

The main difficulty in proving the conjecture can be seen from
the classical factor-two argument. Consider an operation that
finishes last. Before it starts, density ensures that its machine
and its job are never idle simultaneously. During its processing,
both are busy. The sum of their loads thus equals the makespan
plus the total time during which both are busy. Since each load
is at most $\beta$, this gives $\Cmax\le2\beta$. Although the
last operation guarantees some overlap, its duration can be
arbitrarily small relative to $\beta$.

Earlier analyses used the structure of idle intervals to sharpen
this estimate. \citet{ChenHuangTang2010} derived sufficient
conditions for the conjecture when the machine that finishes last
has at most two idle intervals. \citet{VolchkovaKotov2015}
examined the idle intervals of the job that finishes last in
reverse chronological order and derived restrictions on a
reduced counterexample.

We examine the idle intervals of both the machine and the job
of a last operation. Each is idle for at least $\Cmax-\beta$
time units. We show that a makespan close to $2\beta$ forces a
large volume of processing on other machine--job pairs during
these intervals. The key observation is that whenever job~$j$
is idle, every machine that will process it later must be busy.
Several idle jobs may require the same machine later, so counting
a busy machine for each such job can overestimate the work in
progress.
To account for these shared requirements, we examine the schedule
in reverse chronological order. For each machine~$i$ and job~$j$,
we use the time that $i$ spends processing $j$ on selected later
intervals as a weight. Summed over jobs that are currently idle,
these weights cannot exceed the busy time of machine~$i$ on
those later intervals. We use a \emph{potential function} to
relate the processing already counted to the idle intervals
still to be examined. By comparing the contributions of machines
and jobs one pair at a time, we show that the potential never
decreases as we move backward. Its initial and final values
then yield the workload inequality.

\paragraph{Organization}
Section~\ref{sec:prelim} describes the greedy rule in terms of
bipartite matchings and presents the Chen--Strusevich construction
that establishes sharpness in Theorem~\ref{thm:main}.
Section~\ref{sec:proof} proves the workload inequality, and
Section~\ref{sec:equality} characterizes equality and determines
the minimum number of jobs needed to attain $2-1/m$.
Section~5 derives sharper bounds for square instances and
determines the exact worst-case ratio when all nonzero processing
times are equal or when $m\le9$.
Section~6 concludes with an open question for square instances
of order at least ten.

\section{Preliminary}\label{sec:prelim}

\subsection{The operation graph and the greedy rule}

The two capacity constraints of the open shop have a natural
graph representation. The bipartite \emph{operation graph}
$G=(\Mach\cup\Jobs,E)$ has an edge $ij$ for each operation
$O_{ij}$ with $p_{ij}>0$. We identify each operation with its
edge. A vertex is \emph{busy} when an incident operation is in
process and \emph{idle} otherwise. The operations in process
at any instant form a matching, since no two can share a machine
or a job. In this notation, a schedule is dense if, for every
$ij\in E$ and every $t\in[0,s_{ij})$, at least one of $i$ and
$j$ is busy.

A \emph{decision epoch} is time zero or a time at which one or
more operations finish. To determine which operations can start
at an epoch $t$, consider the schedule immediately after all
completions at $t$ and before any new starts. Operations finishing
at $t$ release their machines and jobs simultaneously. Operations
that started before $t$ and finish after $t$ continue without
interruption, so their machines and jobs remain busy. The
\emph{eligible graph} at $t$ has the free machines and jobs as
vertices and the unstarted operations between them as edges.

The greedy rule starts the operations of an
\emph{inclusion-maximal matching} in the eligible graph, that is,
a matching to which no further eligible edge can be added.
A \emph{maximum-cardinality matching} has the largest number of
edges among all matchings in that graph. Every maximum-cardinality
matching is maximal, but a maximal matching may contain fewer
edges.

The greedy rule generates exactly the dense schedules.
Maximality ensures that every operation still waiting to start
has a busy endpoint. No endpoint becomes idle before the next
completion. Conversely, in a dense schedule the operations
starting at each decision epoch must form a maximal matching,
since otherwise an unstarted operation would have two idle
endpoints. Moreover, an operation starting strictly between two
decision epochs would have had two idle endpoints immediately
before its start, contradicting density.

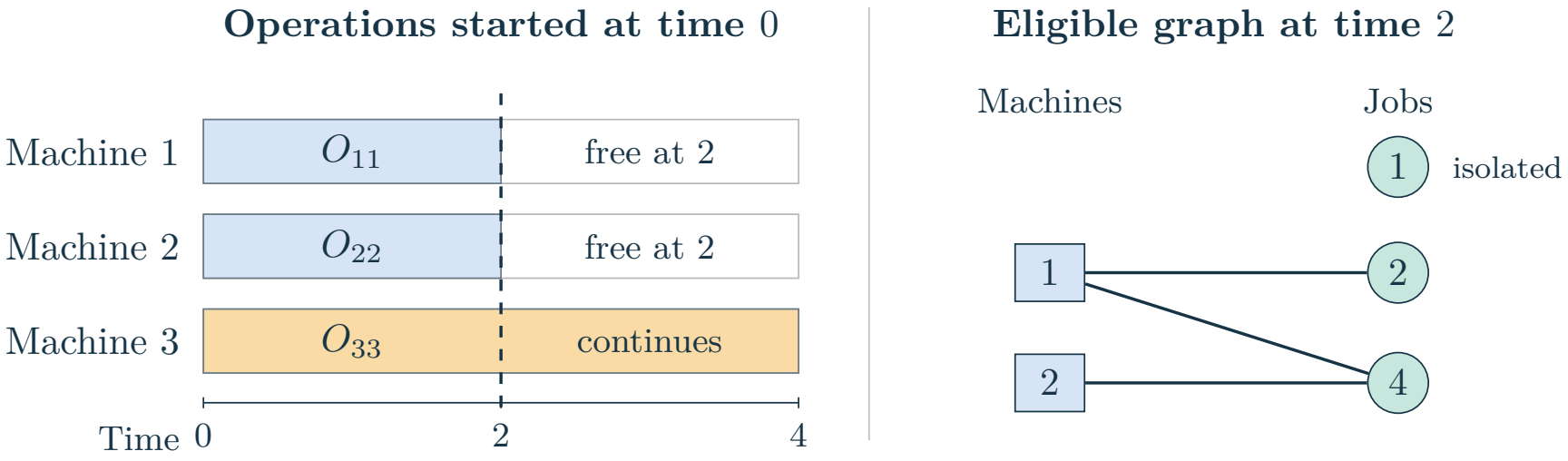
\begin{figure}[!htb]
\centering
\begin{adjustbox}{max width=.7\linewidth}
\begin{tikzpicture}[x=1cm,y=1cm,font=\small,text=ink,
 mac/.style={rectangle,draw=ink,fill=sky,
             minimum width=6.3mm,minimum height=5.2mm,
             inner sep=1pt},
 jb/.style={circle,draw=ink,fill=sea,inner sep=1pt,
            minimum size=5.5mm}]
\node[font=\small\bfseries] at (2.7,3.77)
 {Operations started at time $0$};
\foreach \i/\y in {1/2.64,2/1.78,3/.92}{
 \node[anchor=east] at (-.08,\y){Machine $\i$};
 \draw[black!28] (0,\y-.29) rectangle (5.4,\y+.29);
}
\foreach \i/\y in {1/2.64,2/1.78}{
 \draw[fill=sky,draw=ink!65]
   (0,\y-.29) rectangle (2.7,\y+.29);
 \node at (1.35,\y){$O_{\i\i}$};
 \node[font=\footnotesize] at (4.05,\y){free at $2$};
}
\draw[fill=ochre,draw=ink!65] (0,.63) rectangle (5.4,1.21);
\node at (1.35,.92){$O_{33}$};
\node[font=\footnotesize] at (4.05,.92){continues};
\draw[dashed,ink,thick] (2.7,.32)--(2.7,3.2);
\draw[ink] (0,.36)--(5.4,.36);
\foreach \x/\t in {0/0,2.7/2,5.4/4}{
 \draw[ink] (\x,.31)--(\x,.41);
 \node[below,font=\footnotesize] at (\x,.3){$\t$};
}
\node[anchor=east,font=\footnotesize] at (-.08,.04){Time};
\draw[black!25] (6.04,.02)--(6.04,3.95);
\node[font=\small\bfseries] at (9.26,3.77)
 {Eligible graph at time $2$};
\node[font=\footnotesize] at (7.68,3.1){Machines};
\node[font=\footnotesize] at (10.84,3.1){Jobs};
\node[mac] (m1) at (7.68,1.54){1};
\node[mac] (m2) at (7.68,.54){2};
\node[jb] (j1) at (10.84,2.5){1};
\node[jb] (j2) at (10.84,1.54){2};
\node[jb] (j4) at (10.84,.54){4};
\draw[ink,thick] (m1)--(j2) (m2)--(j4) (m1)--(j4);
\node[anchor=west,font=\scriptsize] at (11.2,2.5){isolated};
\end{tikzpicture}
\end{adjustbox}
\caption{A decision epoch at time~2. The left panel shows only
operations started at time zero. The right panel shows the
eligible graph after $O_{11}$ and $O_{22}$ finish and before
any new operation starts. 
}
\label{fig:epoch}
\end{figure}

Figure~\ref{fig:epoch} illustrates the distinction between the
two matching criteria. Consider three machines and four jobs
with processing-time matrix
\[
 (p_{ij})=
 \begin{pmatrix}
 2&1&1&1\\
 0&2&0&1\\
 0&0&4&1
 \end{pmatrix},
\]
where rows correspond to machines and columns to jobs.
The operation graph has eight edges. The four zero entries
indicate that $O_{21}$, $O_{23}$, $O_{31}$, and $O_{32}$ are
absent.

Suppose $O_{11}$, $O_{22}$, and $O_{33}$ start at time zero.
At time~2, $O_{11}$ and $O_{22}$ finish, whereas $O_{33}$
continues until time~4. Machines~1 and~2 and jobs~1, 2, and~4
are now free. Of the five unstarted operations, $O_{13}$ is
ineligible because job~3 is busy, and $O_{34}$ is ineligible
because machine~3 is busy. The three eligible operations are
therefore $O_{12}$, $O_{14}$, and $O_{24}$. Job~1 is isolated
in the eligible graph because its only operation has finished.

Starting $O_{14}$ alone is a maximal choice because $O_{12}$
shares machine~1 with $O_{14}$ and $O_{24}$ shares job~4 with
it. Alternatively, $O_{12}$ and $O_{24}$ can start together.
They form a maximum-cardinality matching because they occupy
both free machines.

\subsection{Sharpness}\label{sec:sharp}

Requiring a maximum-cardinality matching rules out the choice
of $O_{14}$ alone in Figure~\ref{fig:epoch}. It nevertheless
leaves the worst-case ratio $R_m$ unchanged. The construction
of \citet{ChenStrusevich1993}, described by
\citet{Strusevich2022}, allows all machines to
remain busy while one job waits. Once only that job remains,
its operations must run in succession.

Let $m\ge2$. Index the machines by $1,\ldots,m$ and the jobs
by $0,\ldots,m$. Set $p_{ii}=0$ for $1\le i\le m$ and
$p_{ij}=1$ for $j\ne i$. Every machine has load $m$.
Job~0 has load $m$, and each other job has load $m-1$.
Thus $P=m^2$ and $\beta=m$.
Let slot~$s$ denote the interval $[s-1,s)$.

In each slot $s=1,\ldots,m-1$, assign machine~$i$ to the
unique job in $\{1,\ldots,m\}$ congruent to $i+s$ modulo~$m$.
These cyclic shifts keep all $m$ machines busy and complete
every operation except those of job~0. Process job~0 on
machines $1,\ldots,m$ in succession. Each of the first $m-1$
matchings has maximum cardinality because it covers all
machines. Each subsequent matching has maximum cardinality
because all remaining edges are incident to job~0. The resulting
dense schedule has makespan $\Cmax=(m-1)+m=2m-1$.

For an optimal schedule, use cyclic shifts modulo $m+1$ to
include job~0 from the first slot. In each slot $s=1,\ldots,m$,
assign machine~$i$ to job $(i+s)\bmod(m+1)$. The jobs assigned
in each slot are distinct, and machine~$i$ processes every job
except job~$i$ exactly once. The schedule has length $m=\beta$,
so it is optimal. Consequently,
\[
 \frac{\Cmax}{\Copt}=\frac{2m-1}{m}=2-\frac1m,
 \qquad
 P(2\beta-\Cmax)=m^2=\beta^2 .
\]
Thus the construction attains equality in both the workload
inequality and the approximation guarantee.
Figure~\ref{fig:dispatch} illustrates the two schedules for $m=5$.

\begin{figure}[!htb]
\centering
\begin{adjustbox}{max width=.8\linewidth}
\begin{tikzpicture}[x=.85cm,y=.51cm,font=\small,text=ink]
\node[font=\small\bfseries] at (4.5,6.15)
 {Dense schedule ($\Cmax=9$)};
\node[font=\small\bfseries] at (13,6.15)
 {Optimal schedule ($\Copt=5$)};
\foreach \i in {1,...,5}{
 \node[anchor=east] at (-.12,5.5-\i) {Machine $\i$};
 \foreach \t in {1,...,9}{
  \draw[black!18] (\t-1,5-\i) rectangle ++(1,1);
 }
 \foreach \t in {1,...,4}{
  \pgfmathtruncatemacro{\job}{1+mod(\i+\t-1,5)}
  \filldraw[fill=sky,draw=white]
    (\t-1,5-\i) rectangle ++(1,1);
  \node at (\t-.5,5.5-\i) {\job};
 }
 \filldraw[fill=ochre,draw=white]
   (3+\i,5-\i) rectangle ++(1,1);
 \node[font=\small\bfseries] at (3.5+\i,5.5-\i) {0};
 \foreach \t in {1,...,5}{
  \pgfmathtruncatemacro{\job}{mod(\i+\t,6)}
  \ifnum\job=0
    \def\cellshade{ochre}
  \else
    \def\cellshade{sky}
  \fi
  \filldraw[fill=\cellshade,draw=white]
    (9.5+\t,5-\i) rectangle ++(1,1);
  \node at (10+\t,5.5-\i)
    {\ifnum\job=0\bfseries\fi\job};
 }
}
\foreach \t in {1,...,9}{
 \node[font=\scriptsize] at (\t-.5,5.4) {\t};
}
\foreach \t in {1,...,5}{
 \node[font=\scriptsize] at (10+\t,5.4) {\t};
}
\draw[ink!70] (4,0)--(4,5);
\end{tikzpicture}
\end{adjustbox}
\caption{The Chen--Strusevich instance with five machines and six
jobs. Columns represent unit time slots and entries are job indices.
Both schedules use maximum-cardinality matchings at every decision
epoch. 
}
\label{fig:dispatch}
\end{figure}

For $n>m+1$, appending zero columns to the processing matrix
adds jobs with no operations and leaves both schedules unchanged.
For $m>n\ge2$, apply the construction to $n$ machines and $m$
jobs and transpose the processing matrix and both schedules.
Transposition preserves feasibility, density, matching
cardinalities, and makespans. The resulting ratio is
$2-1/n=2-1/q$. Finally, if $q=1$, all operations share a
machine or a job, so every dense schedule has makespan
$P=\beta=\Copt$. These cases establish all the attainment
claims in Theorem~\ref{thm:main}.

\section{Proof of the workload inequality}\label{sec:proof}

Fix a dense schedule. We will infer which vertices must be busy
on an earlier interval from the operations in process on a later one. 

\begin{lemma}\label{lem:coverage}
If $O_{ij}$ is in process at time $t$, then at every time in
$[0,t)$ at least one of $i$ and $j$ is busy.
\end{lemma}
\begin{proof}
Density gives the assertion on $[0,s_{ij})$. Nonpreemption
implies that both endpoints are busy on $[s_{ij},t)$.
\end{proof}

\subsection{Reduction to two sets of idle intervals}\label{sec:selection}

Choose an operation $O_f=O_{\mi\jo}$ completing at $\Cmax$.
Call its machine $\mi$ and job $\jo$ the \emph{distinguished
vertices}, and write $p_f=p_{\mi\jo}$. By Lemma~\ref{lem:coverage},
at every time in $[0,\Cmax)$ at least one of these vertices is
busy. Let $w$ be the total time during which both are busy.
Inclusion--exclusion gives
\[
 \Cmax=L_{\mi}+p_{\jo}-w\le 2\beta-p_f ,
\]
since $w\ge p_f$. This gives the conjectured ratio $2-1/m$ when
$p_f\ge\beta/m$ \citep{VolchkovaKotov2015}. At the other extreme,
let $p_{\max}=\max_{i,j}p_{ij}$ and $L_{\max}=\max_i L_i$.
The estimate of Anna Racsm\'any, reported by
\citet{BaranyFiala1982}, gives
\[
 \Cmax\le L_{\max}+\sum_{i\ne\mi}p_{i\jo}
         \le L_{\max}+(m-1)p_{\max}.
\]
This also gives the ratio $2-1/m$ when $p_{\max}\le\beta/m$. Neither estimate by itself
settles the case $p_f<\beta/m<p_{\max}$.

Let $S$ be the excess of the makespan over the maximum load and
$x$ its distance below $2\beta$. Then
\[
 S=\Cmax-\beta,\qquad
 x=2\beta-\Cmax=(\beta-L_{\mi})+(\beta-p_{\jo})+w .
\]
In particular, $S\ge0$, $x\ge p_f>0$ and $S+x=\beta$. To prove
the workload inequality we need $x\ge\beta^2/P$. If $S=0$, this
follows from $P\ge\beta$. Suppose $S>0$. When $x$ is small, both
distinguished vertices have loads close to $\beta$ and spend
little time busy simultaneously. We show that the resulting idle
intervals force a large volume of processing elsewhere.

Since its load is at most $\beta$, each distinguished vertex
is idle for at least $S$ time units. Select a subset $A$ of the idle time of $\mi$ and a subset $B$
of the idle time of $\jo$, each of length $S$. The selections may
be arbitrary finite unions of left-closed, right-open subintervals
of $[0,\Cmax)$. Lemma~\ref{lem:coverage} implies that $A$ and
$B$ are disjoint, that $\jo$ is busy throughout $A$, and that
$\mi$ is busy throughout $B$.

Partition $A$ and $B$ at the decision epochs into positive-length
\emph{elementary intervals} on which the matching in process is
constant. These intervals may contain proper subintervals of
operations. The partition is used only to measure processing time.
Let $\slc_A$ and $\slc_B$ be the two families of elementary
intervals and $\slc=\slc_A\cup\slc_B$. For $s\in\slc$, write
$h_s$ for its length and $r_s$ for the cardinality of its matching.
The volume of processing on $A\cup B$ is
\[
                         T=\sum_{s\in\slc} h_s r_s .
\]
The complement of $A\cup B$ in $[0,\Cmax)$ has length
$\Cmax-2S=x$. At least one operation is in process at every
instant in this complement, so $P\ge T+x$. Thus
it suffices to prove $x(T+x)\ge\beta^2$. Since $\beta=S+x$,
this is equivalent to either of the inequalities
\[
      T-2S\ge\frac{S^2}{x},\qquad
      \frac{T+x}{\beta^2}\ge\frac1x .
\]
The first has a direct scheduling interpretation. Exactly one
distinguished vertex is busy at each time in $A\cup B$, so
$T-2S$ is the processing volume on these sets that involves
neither distinguished vertex. The second inequality suggests how
to prove the first. We construct a potential that starts at $1/x$,
ends at $(T+x)/\beta^2$ and never decreases as we examine the
selected intervals in reverse chronological order.

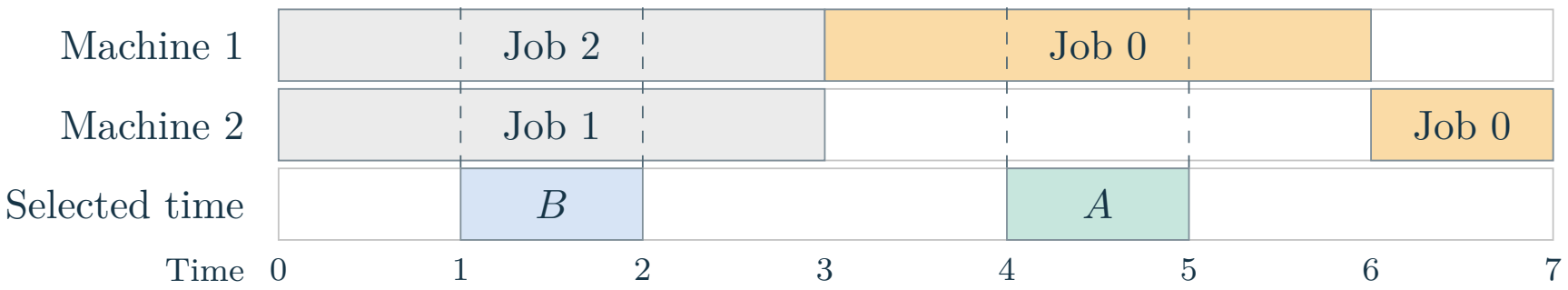
\begin{figure}[!htb]
\centering
\begin{adjustbox}{max width=.7\linewidth}
\begin{tikzpicture}[x=1.56cm,y=.68cm,font=\small,text=ink]
\foreach \y/\name in {2/Machine 1,1/Machine 2,0/Selected time}{
 \node[anchor=east] at (-.10,\y+.50) {\name};
 \draw[black!23] (0,\y+.05) rectangle (7,\y+.95);}
\foreach \y/\s/\t/\labeltext/\shadecell in
 {2/0/3/Job 2/black!8,2/3/6/Job 0/ochre,1/0/3/Job 1/black!8,1/6/7/Job 0/ochre,0/1/2/$B$/sky,0/4/5/$A$/sea}{
 \filldraw[fill=\shadecell,draw=ink!55] (\s,\y+.05) rectangle (\t,\y+.95);
 \node at ({(\s+\t)/2},\y+.50) {\labeltext};}
\foreach \s in {1,2,4,5}{\draw[dashed,ink!75] (\s,.96)--(\s,3.1);}
\foreach \s in {0,...,7}{\node[font=\scriptsize] at (\s,-.32){\s};}
\node[anchor=east,font=\scriptsize] at (-.10,-.32){Time};
\end{tikzpicture}
\end{adjustbox}
\caption{Selecting idle time inside processing intervals. Machine~2
is idle on $A$, and job~0 is idle on $B$. The dashed lines mark
the selection boundaries. Job~0 runs uninterrupted on machine~1
from time~3 to time~6.}
\label{fig:cuts}
\end{figure}

The freedom to select only part of an idle interval will be
important in the equality proof. In Figure~\ref{fig:cuts},
$(\mi,\jo)=(2,0)$, $P=10$, $\beta=6$ and $\Cmax=7$.
Both distinguished vertices have three units of idle time, but
$S=1$. Choosing $A=[4,5)$ and $B=[1,2)$ gives $T=3$ and $x=5$.
Here $T-2S=1>S^2/x=1/5$. The boundaries of the selected sets
do not affect the processing of any operation.

\begin{figure}[!htb]
\centering
\begin{adjustbox}{max width=.7\linewidth}
\begin{tikzpicture}[x=1.22cm,y=.64cm]
\foreach \i in {0,...,4}{
 \node[anchor=east,font=\small] at (-.12,{4.5-\i}) {Machine $\i$};
 \foreach \s in {0,...,8}{\draw[black!12] (\s,4-\i) rectangle ++(1,1);}
}
\newcommand{\tile}[4]{\filldraw[draw=white,line width=.8pt,fill=#4] (#1,4-#2) rectangle ++(1,1);
\node[font=\small,text=ink] at (#1+.5,4.5-#2) {$#3$};}
\foreach \i in {0,...,4}{\foreach \s in {0,1}{
 \pgfmathtruncatemacro{\jj}{3+mod(\i+\s,5)}
 \tile{\s}{\i}{\jj}{sky}}}
\foreach \i in {0,1,2}{\foreach \s in {0,1,2}{
 \pgfmathtruncatemacro{\jj}{mod(\i+3-\s,3)}
 \pgfmathtruncatemacro{\col}{2+\s}\pgfmathtruncatemacro{\rowidx}{2+\i}
 \tile{\col}{\rowidx}{\jj}{sea}}}
\tile{5}{0}{1}{sky}\tile{5}{1}{2}{sky}
\tile{6}{0}{2}{sky}\tile{6}{1}{1}{sky}
\tile{7}{1}{0}{sea}\tile{8}{0}{0}{ochre}
\foreach \s in {0,...,9}{\node[font=\scriptsize,text=ink] at (\s,-.42) {\s};}
\node[font=\scriptsize,anchor=east,text=ink] at (-.12,-.42){Time};
\foreach \s in {2,5,7,8}{\draw[ink!60] (\s,0)--(\s,5);}
\foreach \s/\lab in {1/B,3.5/A,6/B,7.5/A,8.5/O_f}
 \node[font=\small,text=ink] at (\s,5.5) {$\lab$};
\draw[->,thick,ink] (8,6.25)--(0,6.25) node[midway,above,font=\small]{Reverse chronological order};
\end{tikzpicture}
\end{adjustbox}
\caption{A dense schedule attaining equality in the workload
inequality. Entries are job indices. The idle intervals of machine~0
and job~0 have lengths $1,2,3,2$ in reverse chronological order.
The last operation $O_f$ runs alone.}
\label{fig:scan}
\end{figure}
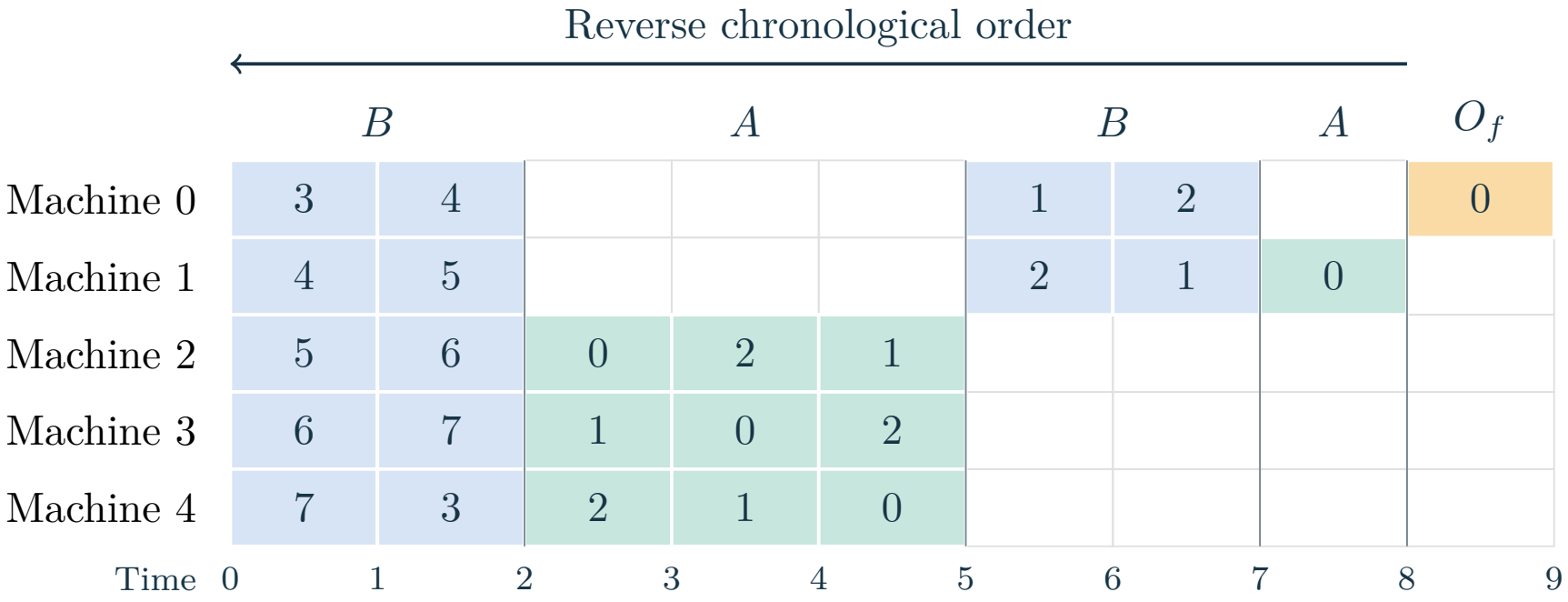

Figure~\ref{fig:scan} shows an instance attaining equality. The
operations have unit length, with machines indexed by $0,\ldots,4$
and jobs by $0,\ldots,7$. All machines are busy on $[0,2)$.
On $[2,5)$ every unstarted operation belongs to one of the
continuously busy jobs $0,1,2$. On $[5,7)$ every remaining
operation requires machine~0 or~1, both busy. From time~7 onward
only job~0 remains. Thus the schedule is dense. The operation
graph has maximum degree five. By K\"onig's edge-coloring
theorem, its edges decompose into five matchings \citep{Diestel2005}.
Processing one matching per slot gives $\Copt=\beta=5$.

Here $P=25$, $\Cmax=9$, $S=4$ and $x=1$. The full idle sets
have length $S$ each and contain $T=24$ units of processing.
Thus $T-2S=S^2/x=16$.

\subsection{A potential function for the reverse order}

Lemma~\ref{lem:coverage} turns information about later processing
into a constraint on earlier intervals. Examining the schedule
backward therefore lets us use every operation already encountered
to determine which vertices must be busy on the current interval.

Order $\slc$ by decreasing start time. Write $s\prec t$ if $s$
precedes $t$ in this order, so $s$ occurs \emph{later} than $t$
in the schedule. A step of the analysis scans one interval. At a
cut after any prefix of this order, let $A^-,B^-$ be the portions
of $A,B$ already scanned and $A^+,B^+$ the portions still to be
scanned. For a union of intervals $D$, write $|D|$ for its length.
Set
\[
        a=x+|A^-|=\beta-|A^+|,\qquad
        b=x+|B^-|=\beta-|B^+| .
\]
Both quantities increase from $x$ to $\beta$. Their product
provides the two normalizing factors we need. Dividing $x$ by
the initial product gives $1/x$, and dividing $T+x$ by the final
product gives $(T+x)/\beta^2$.

To count each unit of work exactly once, we assign it to one
endpoint of its edge. On $A$ count each operation's processing at its job, and on $B$
count it at its machine. Accordingly, for a vertex $v$ write
$K_v$ for the set on which processing is counted at $v$ and
$\opp_v$ for the other set. Use the same superscripts $-$ and $+$
for the scanned and unscanned portions of these sets. Write
$D_v=x+|\opp_v^-|$. Table~\ref{tab:conventions} summarizes the
conventions for the two sides of $G$.

\begin{table}[!htb]
\centering
\caption{Assignment of processing to vertices in the reverse order.
Each unit of work on $A$ is assigned to its job and each unit
on $B$ to its machine.}
\label{tab:conventions}
\begin{adjustbox}{max width=.4\linewidth}
\begin{tabular}{@{}lccc@{}}
\toprule
Vertex $v$ & Counted set $K_v$ & Other set $\opp_v$ & $D_v$\\
\midrule
Job $j\in\Jobs$ & $A$ & $B$ & $b$\\
Machine $i\in\Mach$ & $B$ & $A$ & $a$\\
\bottomrule
\end{tabular}
\end{adjustbox}
\end{table}

For any vertex $v$, denote its busy time in a set
$D$ by $\busy_v(D)$ and its idle time by
$\idle_v(D)=|D|-\busy_v(D)$. Define
\[
 X_v=\busy_v(K_v^-),\qquad
 Y_v=\busy_v(\opp_v^-),\qquad
 Z_v=\busy_v(\opp_v^+).
\]
Thus $X_v$ is the processing already counted at $v$. On the
other set, $Y_v$ and $Z_v$ separate the busy time already scanned
from the busy time yet to be scanned. Every unit
of processing on the scanned intervals contributes to exactly one
$X_v$. In particular, $\sum_v X_v$ increases from zero to $T$.

The expression $(x+\sum_v X_v)/(ab)$ has the desired initial
and final values. Its common denominator, however, decreases the
contribution of every job with $X_j>0$ whenever $b$ increases.
For a job idle on the current $B$ interval, Lemma~\ref{lem:coverage}
forces every machine that processed it on $A^-$ to be busy.
For a job busy on that interval the lemma imposes no such constraint.
We therefore choose a denominator for each job that increases on
$B$ only when that job is idle. The symmetric condition applies to
machines on $A$.

Specifically, define
\[
 U_v=\beta-\busy_v(K_v^+),\qquad
 V_v=\beta-\idle_v(\opp_v^+)=D_v+Z_v .
\]
Both factors belong to $[x,\beta]$. On an interval in $K_v$,
$U_v$ increases by the interval length if $v$ is busy and remains
unchanged otherwise. On an interval in $\opp_v$, $V_v$ increases
by the interval length if $v$ is idle and remains unchanged otherwise.
The other factor is constant in each case. Replacing $ab$ by
$U_vV_v$ in the contribution of vertex $v$ preserves the two
endpoint values and restricts losses to idle vertices. This gives
the potential
\[
       \Psi=\frac{x}{ab}+\sum_{v\in\Mach\cup\Jobs}\phi_v,
       \qquad \phi_v=\frac{X_v}{U_vV_v}.
\]
Initially $\Psi=1/x$. After the last interval $a=b=U_v=V_v=\beta$
for all $v$, so $\Psi=(T+x)/\beta^2$.

Equality in $P\ge T+x$ requires exactly one operation in process
at every time outside $A\cup B$. To track how much of the load
bound at $v$ is used on the selected intervals, define its
\emph{slack}
$\lambda_v=\beta-\busy_v(A\cup B)\ge0$. It is independent of the
cut. In Figure~\ref{fig:cuts}, for example, machine 1 has load six
but is busy for only two units of selected time, so its slack is
four. The slack enters the estimate of how much a busy vertex
contributes to the change in $\Psi$. By construction,
\[
 U_v-X_v=\lambda_v+Y_v+Z_v,\qquad D_v-Y_v\ge x .
\]
Using $V_v=D_v+Z_v$ gives the identity
\begin{equation}\label{eq:balance}
 D_v(U_v-X_v)-Y_vV_v
       = D_v\lambda_v+(D_v-Y_v)Z_v\ge0 .
\end{equation}
The right-hand side vanishes exactly when $\lambda_v=Z_v=0$.
These two equality conditions will determine the structure of
extremal schedules in Section~\ref{sec:equality}.

\subsection{Monotonicity by comparison of machine--job pairs}

On a $B$ interval, busy machines gain in the potential and idle
jobs may lose. Each idle job can be associated with the machines
that processed it on the part of $A$ already scanned. Comparing
the corresponding contributions one pair at a time will show
that the gains cover the losses. The argument for $A$ is symmetric.

For the step scanning $s\in\slc$, write $h=h_s$ and use $\Delta$
for the value after the step minus the value before it. All
unmarked quantities refer to the cut immediately before $s$, so
the unscanned intervals include $s$. Let $W_s$ consist of the busy
vertices $v$ for which $s\subseteq K_v$. For $v\in W_s$ define
\begin{equation}\label{eq:margin}
 \rho_v(s)=\frac{h[D_v\lambda_v+(D_v-Y_v)Z_v]}
                    {D_v V_v U_v(U_v+h)},\qquad
 \rho(s)=\sum_{v\in W_s\setminus\{\mi,\jo\}}\rho_v(s).
\end{equation}
The term $\rho_v(s)$ is the nonnegative remainder in the
decomposition of $\Delta\phi_v$ below. The sum $\rho(s)$ omits
the distinguished vertices because the contribution from the one
that is busy offsets the decrease in $x/(ab)$.

\begin{lemma}\label{lem:increment}
For every $s\in\slc$, the potential satisfies
$\Delta\Psi\ge\rho(s)\ge0$.
\end{lemma}
\begin{proof}
First let $s\in\slc_B$. In this step $b$ increases by $h$ while
$a$ is fixed. Let $I$ be the set of busy machines on $s$ and
$J$ the set of idle jobs on $s$. Thus $W_s=I$. Write
$f_h(z)=1/[z(z+h)]$ for $z>0$.

For $i\in I$, both $U_i$ and $X_i$ increase by $h$, and $D_i=a$.
By \eqref{eq:balance},
\[
 \Delta\phi_i=\frac{h(U_i-X_i)}{V_i U_i(U_i+h)}
             =\frac{h}{a}Y_i f_h(U_i)+\rho_i(s).
\]
For $j\in J$, only $V_j$ changes in $\phi_j$, and
$U_j\ge\beta-|A^+|=a$. Therefore
\[
 -\Delta\phi_j=\frac{hX_j}{U_j V_j(V_j+h)}
             \le\frac{h}{a}X_j f_h(V_j).
\]
All other vertex contributions are unchanged.

For every pair $i,j$, let $c_{ij}$ be the processing time of
$O_{ij}$ on $A^-$, with $c_{ij}=0$ for an absent operation.
The row sums are $Y_i$ and the column sums are $X_j$. If
$c_{ij}>0$, the corresponding processing occurs later in the
schedule than every interval in $B^+$. Lemma~\ref{lem:coverage}
has two consequences. First, if $j\in J$, then $i\in I$.
Second, throughout $B^+$, machine $i$ can be idle only when job $j$
is busy. By the definitions of $U_i$ and $V_j$,
\[
 U_i=b+\idle_i(B^+),\qquad V_j=b+\busy_j(B^+).
\]
The idle time of $i$ in $B^+$ is contained in the busy time of
$j$ there. Hence $U_i\le V_j$, and $V_j-U_i$ is exactly the
time in $B^+$ during which both vertices are busy.

Since $f_h$ is decreasing, the two consequences above give
\begin{equation}\label{eq:pair}
 \sum_{j\in J} X_j f_h(V_j)
 =\sum_{j\in J}\sum_{i\in I} c_{ij} f_h(V_j)
 \le\sum_{i\in I}\sum_{j\in J} c_{ij} f_h(U_i)
 \le\sum_{i\in I} Y_i f_h(U_i).
\end{equation}
The last inequality uses $\sum_{j\in J}c_{ij}\le Y_i$ separately
for each machine $i$. Thus even when several idle jobs require the
same machine to be busy, their combined coefficients cannot exceed
the processing already performed by that machine on $A^-$.

Multiplying this comparison by $h/a$ and substituting the
individual gains and losses shows that the sum of the vertex
contributions increases by at least
$\sum_{i\in I}\rho_i(s)$. Machine $\mi$ is busy throughout $B$
and idle throughout $A$, whence
$U_{\mi}=b$, $V_{\mi}=a$, $Y_{\mi}=Z_{\mi}=0$ and
$\lambda_{\mi}=\beta-S=x$. In particular,
$\rho_{\mi}(s)=hx/[ab(b+h)]$. This is exactly the decrease in the
first term of $\Psi$. Hence
\[
   \Delta\Psi\ge-\frac{hx}{ab(b+h)}+\sum_{i\in I}\rho_i(s)
              =\rho(s)\ge0 .
\]

For $s\in\slc_A$, interchange the machine and job sides,
$A$ and $B$, and $a$ and $b$. The matrix of processing times
on $B^-$ has row sums $X_i$ and column sums $Y_j$. Each positive
entry in the row of an idle machine $i$ corresponds to a busy job
$j$ with $U_j\le V_i$. The factor $h/a$ becomes $h/b$, and
$\rho_{\jo}(s)=hx/[ab(a+h)]$ cancels the decrease in $x/(ab)$.
\end{proof}

\begin{proof}[Proof of Theorem~\ref{thm:main}]
For $S>0$, summing Lemma~\ref{lem:increment} over the intervals
in reverse chronological order gives, for every selection $A,B$,
\begin{equation}\label{eq:terminal}
 \frac{P}{\beta^2}\ge\frac{T+x}{\beta^2}
    \ge\frac1x+\sum_{s\in\slc}\rho(s)\ge\frac1x .
\end{equation}
It follows that $Px\ge\beta^2$, which also holds for $S=0$.
Substituting $x=2\beta-\Cmax$ proves the workload inequality.
The ratio bound follows from $\beta\le\Copt$,
$P\le q\beta$ and $q\le m$. Section~\ref{sec:sharp} establishes
attainment.
\end{proof}

Figure~\ref{fig:scan} illustrates how the pairwise comparison can
be tight. Immediately before we scan $[4,5)\subseteq A$,
$(a,b)=(2,3)$. On $B^-$, machines~0 and~1 have each processed
jobs~1 and~2 for one unit apiece. Both machines are now idle
with $V_i=2$ for $i=0,1$, and both jobs are busy with $U_j=2$
for $j=1,2$. Each of the four pairs contributes
$(h/b)f_1(2)=(1/3)(1/6)=1/18$ on each side of the transposed
comparison in \eqref{eq:pair}. Each machine therefore loses $1/9$ and each
job gains $1/9$. Job~0 gains a further $1/18$, exactly the
decrease in $x/(ab)$. The potential is unchanged, as it must be at every step
when the workload inequality is tight.

\section{Equality in the workload inequality}\label{sec:equality}

We now characterize the dense schedules attaining equality in
the workload inequality. When $\Cmax=\beta$,
equality is equivalent to $P=\beta$. In that case all operations
share a vertex of load $\beta$. When $\Cmax>\beta$, equality
forces the potential to remain constant at every step, for
\emph{every} choice of the selected intervals. This requirement restricts which operations can run
between consecutive changes in the identity of the idle
distinguished vertex.

In Figure~\ref{fig:scan}, reading
backwards from the final operation gives four successive groups.
The first introduces one machine, the second two jobs, and the third
three machines. In the fourth group all five machines process jobs
absent from the first three groups and the final operation.
This alternation occurs in every nontrivial equality schedule.
We first describe it precisely, then show that each admissible
sequence of groups can be realized by a schedule of unit operations.

Delete vertices of zero load, which do not affect the schedule.
We may transpose the processing matrix and schedule to interchange
the machine and job sides. This interchanges the roles of
$\mi,\jo$ and of $A,B$. Write $k$
and $n'$ for the resulting numbers of machines and jobs. In the
description below, we require the full idle sets of the distinguished
vertices to partition the time before $O_f$. A \emph{block} is a
maximal interval on which the same distinguished vertex is idle.
Its type is $A$ if $\mi$ is idle and $B$ if $\jo$ is idle. Order blocks in reverse chronological
order, starting immediately before $O_f$. At the beginning of each
block in this order, a vertex is \emph{previously used} if it
occurs in $O_f$ or in a preceding block, and \emph{new} otherwise.
These designations are fixed throughout that block.

\begin{theorem}\label{thm:blocks}
Let a feasible schedule have $\Cmax>\beta$, and choose any operation
$O_f$ completing at $\Cmax$. The schedule is dense and satisfies
$P(2\beta-\Cmax)=\beta^2$ if and only if, after a possible
transposition, it has the following form for some time unit $u>0$.

In units of $u$, the operation $O_f$ has length one and runs
alone. Alternating blocks
partition the remainder of the schedule. Either type may occur
first in reverse order. Each operation other than $O_f$ is contained
in one block. Let $\mu$ and $\nu$ be the numbers of previously used
machines and jobs at block entry, initially $\mu=\nu=1$. For each
block except the last, let $N$ be the number of new vertices used
in that block. Only the following operations occur in such a block.
\begin{enumerate}[label=\textup{(\alph*)},leftmargin=*,itemsep=2pt]
\item In an $A$ block, all $\nu$ previously used jobs are processed
continuously on $N\ge\nu$ new machines. The block has length $N$
units and each new machine processes $\nu$ units. Increase $\mu$
by $N$.
\item In a $B$ block, all $\mu$ previously used machines are busy
throughout, processing a total of $N\ge\mu$ new jobs. The block has length $N$ units
and each new job receives $\mu$ units. Increase $\nu$ by $N$.
\end{enumerate}
The last block in reverse order is the first chronologically.
It has type $B$. At entry $\mu=k$ and $\nu=d$ for some $d<k$.
All $k$ machines process only new jobs for $k-d$ units without
idle time. The number of new jobs in this block is at least $k$.

In every such schedule,
\[
       u=\frac{\beta}{k},\qquad P=k\beta,\qquad
       n'\ge k+d,\qquad \Cmax=(2k-1)u .
\]
At each decision epoch the operations started form a
maximum-cardinality matching of the eligible operations.
Furthermore, every sequence of block types and lengths satisfying
the stated integer count and length conditions has a realization
with $u=1$, unit operations, $k+d$ jobs, and $\Copt=\beta$.
\end{theorem}

In particular, equality in the workload inequality requires
$P/\beta$ to be integral. Equality in the approximation guarantee
$\Cmax/\Copt\le2-\beta/P$ additionally requires $\Copt=\beta$.
Section~\ref{sec:attainment} gives an example in which the
workload inequality is tight but $\Copt>\beta$.

\subsection{Saturation and order of processing}

Suppose the schedule is dense, $S>0$ and $Px=\beta^2$. For
\emph{every} admissible choice of $A$ and $B$, all inequalities
in \eqref{eq:terminal} are equalities. Thus
\[
     T=P-x=2S+S^2/x,\quad
     \rho(s)=0, \quad s\in\slc.
\]

If one distinguished vertex had more than $S$ units of idle
time, we could change the selection at that vertex. The next
lemma shows why some such change would make the inequality strict.

\begin{lemma}\label{lem:saturation}
The idle time of each distinguished vertex is exactly $S$.
Outside these idle sets, only $O_f$ runs, occupying the final
$x$ units of time.
\end{lemma}
\begin{proof}
For any vertex $v\notin\{\mi,\jo\}$ busy on an interval of $K_v$,
the vanishing of $\rho_v(s)$ in \eqref{eq:margin} implies $\lambda_v=Z_v=0$
immediately before the corresponding step. Both coefficients
of $\lambda_v$ and $Z_v$ in the numerator are strictly positive.
Consequently $v$ has load $\beta$, is idle outside $A\cup B$,
and is busy for at least $\beta-S=x$ time units in each of $A,B$.

Fix a selection. Since $T>2S$ and the distinguished vertices
contribute exactly $2S$ to $T$, there exists such a vertex $v$.
Suppose a distinguished vertex has more than $S$ units of idle time.
In its selected idle set, remove an interval of positive length
less than $x$ on which $v$ is busy. Replace it by an interval of
equal length from the unselected idle time of the same distinguished
vertex. Both intervals can be chosen sufficiently short because
all the sets are finite unions of intervals. The replacement lies
outside the original $A\cup B$, since the two full idle sets are
disjoint. Thus $v$ is idle on the replacement. It still has positive
busy time on its new $K_v$ but now has less than $\beta$ units of
selected processing. This contradicts the first paragraph applied
to the new selection.

Both full idle sets therefore have length $S$. Their complement has
length $x$, both distinguished vertices are busy there, and
$P-T=x$. Exactly one operation can be in process at any such time,
so it must join $\mi$ and $\jo$. The unique operation on that pair
is $O_f$, which is nonpreemptive and completes at $\Cmax$.
\end{proof}

The two vanishing terms in the remainder have different
consequences. Zero slack fixes the amount of selected processing at the
vertex. The condition $Z_v=0$ fixes the order in which the two
types of processing can occur.

\begin{lemma}\label{lem:order}
If $v\notin\{\mi,\jo\}$ is busy on at least one elementary
interval of $K_v$, then in reverse order
all its processing on $\opp_v$ precedes its first processing on
$K_v$. Its busy time on $\opp_v$ is then at least $x$. Once any vertex $v$ is busy on an interval of
$\opp_v$, it is busy on every subsequent interval of $K_v$ in
reverse order.
\end{lemma}
\begin{proof}
The first assertion follows from $Z_v=0$ and the lower bound
on busy time in the proof of Lemma~\ref{lem:saturation}.
For the second assertion, suppose $v$ is matched to $w$ on an
interval of $\opp_v=K_w$. If $w$ is not distinguished, the first
assertion implies that $w$ has no subsequent processing on
$\opp_w=K_v$ in reverse order. A distinguished $w$ is idle on
$\opp_w$ by definition. Thus $w$ is idle on every such subsequent
interval. These intervals precede the processing of $vw$ in
chronological time, so Lemma~\ref{lem:coverage} forces $v$ to be
busy on each of them.
\end{proof}

It follows that a vertex can be busy on $\opp_v$ in at most one
block. Two such blocks would force processing on $K_v$ in the
intervening block, contrary to Lemma~\ref{lem:order}. Moreover,
no operation crosses a block boundary. Neither distinguished
vertex could participate in a crossing operation, since each is
idle in one of the adjacent blocks. At a transition from $A$ to
$B$ in reverse order, the job of a crossing operation would be
processed on its $K_v$ before its $\opp_v$. At a transition from
$B$ to $A$ the same contradiction holds for the machine.

\subsection{Block lengths and realization}

The order restriction tells us which side of a block is
continuously busy. Equating the processing on that side to the
total processing of the newly introduced vertices determines
the block length.

\begin{proof}[Proof of necessity in Theorem~\ref{thm:blocks}]
Transpose the instance if necessary so that the last block in
reverse order has type $B$. Every machine other than $\mi$ must
process at least one operation on $A$. Otherwise it would be busy
only on $B$, contradicting the first assertion of
Lemma~\ref{lem:order}. Its second assertion implies that every
machine is busy throughout the last block. Each therefore has
load $\beta$ by the proof of Lemma~\ref{lem:saturation}, including
$\mi$ because its idle time is $S$. Hence $P=k\beta$ and
$x=\beta/k$.

In reverse order, each vertex $v$ other than $\mi,\jo$ first occurs
on $\opp_v$. During an $A$ block every previously used job is
continuously busy by Lemma~\ref{lem:order} and the definition of
$A$. No new job can occur there. All machines used in this block
are new, since $\mi$ is idle and every other previously used
machine has already completed its processing on $A$ in reverse
order. Interchanging the two sides gives the corresponding
description of a $B$ block.

We prove inductively that $\mu=a/x$ and $\nu=b/x$ at the beginning
of each block. This holds at the initial cut. Let an $A$ block of
length $\ell$ in the original time scale use $N$ new machines.
Each such machine is idle on all previously scanned $B$ intervals
and busy on all remaining $B$ intervals, a total of $\beta-b$
units of processing. Since the machine has load $\beta$ and occurs
in no other $A$ block, it processes exactly $b$ units in the current
block. Summing processing times on the two sides gives
\[
          \nu\ell=Nb,\qquad \ell=Nx,\qquad N\ge\nu ,
\]
where the last inequality follows from $\ell\ge b$. Both $\mu$
and $a/x$ increase by $N$. For a nonfinal $B$ block each new
job is busy on all remaining $A$ intervals. At least one such
interval exists, so the job has load $\beta$ by the proof of
Lemma~\ref{lem:saturation}. The symmetric calculation gives
$\ell=Nx$, $N\ge\mu$ and a common increment $N$ in $\nu$ and $b/x$.

At entry to the last $B$ block, $a=\beta$ and $b=dx<\beta$,
where $d=\nu$. Its length is $\beta-dx=(k-d)x$. All $k$ machines
are busy simultaneously on new jobs, so there are at least $k$
such jobs and $n'\ge k+d$. Lemma~\ref{lem:saturation} gives
$p_f=x$. This proves the asserted structure with $u=x$.
\end{proof}

\begin{proof}[Proof of sufficiency and realization in Theorem~\ref{thm:blocks}]
Measure time in units of $u$. Within a block, every unstarted
operation in another block occurs later in chronological time.
Both its endpoints have therefore been used previously in reverse
order. The same holds for $O_f$. Throughout an $A$ block all
previously used jobs are busy, and throughout a $B$ block all
previously used machines are busy. This set of busy vertices
meets every operation in the current block as well. Thus every
unstarted operation has a busy endpoint, which proves density.

At a decision epoch in a block, let $g$ denote the size of this
continuously busy set and let $c$ operations continue through the
epoch. Each continuing operation occupies one of the $g$ vertices.
Every eligible edge meets one of the remaining $g-c$ vertices.
The schedule starts exactly $g-c$ operations and therefore selects
a maximum-cardinality matching. The assertion is immediate during
$O_f$ and at the final completion time.

The $A$ blocks have total length $k-1$, since they introduce all
machines except $\mi$. The $B$ blocks before the last have total
length $d-1$, so all $B$ blocks together have length $k-1$.
Each distinguished vertex has load $k$ including $O_f$. A machine
first used in an $A$ block processes $\nu$ units in that block.
Exactly $\nu-1$ units of $B$ have already been scanned, and it is
busy on the remaining $B$ intervals. Its load is therefore
$\nu+(k-1)-(\nu-1)=k$. By symmetry, every job first used before
the last block has load $k$. Each job first used in the last block
has load at most $k-d$. Restoring the original units gives
$\beta=ku$, $P=k\beta$ and $\Cmax=(2k-1)u$. Substitution proves
\eqref{eq:work} with equality.

For a prescribed sequence satisfying the count and length conditions,
take $u=1$. In a nonfinal block, let $g$ be the number of previously
used vertices that must be busy throughout that block. Index these
vertices by $0,\ldots,g-1$ and the $N\ge g$ new vertices by
$0,\ldots,N-1$. In local slot $s=1,\ldots,N$, match each vertex
$i$ of the first set to $(i+s-1)\bmod N$ of the second set.
Each new vertex receives $g$ units of processing. For the last
block set $g=N=k$ and retain the first $k-d$ slots. No pair
repeats within a block, and every edge in a block has an endpoint
new to that block. Thus an edge used in one block cannot
reappear in another. The construction uses $k+d$ jobs. Its operation
graph has maximum degree $k$, so K\"onig's theorem gives
$\Copt=k=\beta$.
\end{proof}

\subsection{Attainment and the number of blocks}\label{sec:attainment}

Return to the original dimensions $m,n$, including vertices of
zero load. For $m\ge2$, attaining $2-1/m$ requires all $m$
machines to have maximum load. The last block in reverse order then
requires at least $m$ new jobs in addition to the job of $O_f$.

\begin{corollary}\label{cor:jobs}
For $m\ge2$, there exists a dense schedule on $m$ machines and
$n$ jobs with $\Cmax/\Copt=2-1/m$ if and only if $n\ge m+1$.
\end{corollary}
\begin{proof}
Attainment forces $\Cmax>\beta$, $P=m\beta$ and $Px=\beta^2$
by \eqref{eq:ratio}. Theorem~\ref{thm:blocks} implies $k=m$.
After zero-load vertices are removed, one side has $m$ vertices
and the other at least $m+1$. Only the job side can have more
than $m$ vertices. Sufficiency follows from Section~\ref{sec:sharp}.
\end{proof}

The distinction between $\beta$ and $\Copt$ is essential here.
The next family attains the workload bound with $P=m\beta$,
yet its ratio to the nonpreemptive optimum is smaller than $2-1/m$.
For $m\ge3$, let job~0 have a unit operation on each machine.
Give each of $m$ other jobs an operation of length $(m-1)/m$
on each machine. Schedule these $m$ jobs by all $m$ cyclic shifts
and then process job~0 serially. The resulting dense schedule has
$\beta=m$, $P=m^2$ and $\Cmax=2m-1$, so \eqref{eq:work} is tight.
A schedule of length $m$ would keep all machines and job~0 busy
throughout. The machine processing the second operation of job~0
would have to complete an integral number of other operations in
$[0,1)$ with no idle time. This is impossible because $m/(m-1)$
is nonintegral. Thus $\Copt>\beta$.

Each successive block must introduce enough vertices to keep
the opposite side busy. Taking the smallest possible number at
every step gives the Fibonacci recurrence and hence a bound on the
number of blocks for given dimensions. Let
$F_1=F_2=1$ and $F_{t+2}=F_{t+1}+F_t$ for $t\ge1$.

\begin{corollary}\label{cor:fibonacci}
For integers $m\ge2$, $n\ge1$ and $r\ge1$, some instance with
$m$ machines and $n$ jobs admits a dense schedule of ratio $2-1/m$
with exactly $r+1$ blocks, excluding $O_f$, if and only if
\[
                   m\ge F_{r+2}\quad\text{and}\quad n\ge m+F_{r+1}.
\]
\end{corollary}
\begin{proof}
As in Corollary~\ref{cor:jobs}, the orientation in
Theorem~\ref{thm:blocks} has $k=m$. Block $r$ has type $A$,
since block $r+1$ has type $B$. Write $\ell_t$ for the length
of block $t$ in units of $u$, for $1\le t\le r$. The continuously
busy side of block $t$ consists of one distinguished vertex and
the vertices introduced by earlier blocks of the opposite type.
Therefore
\[
             \ell_t\ge 1+\ell_{t-1}+\ell_{t-3}+\cdots ,
\]
where only positive indices occur. Equality at every step gives the
componentwise minimum. The resulting sequence begins with 1 and 2,
and subtracting the equation for $t-2$ from that for $t$ gives the
Fibonacci recurrence for $t\ge3$. Thus $\ell_t\ge F_{t+1}$ and
\[
 m=1+\ell_r+\ell_{r-2}+\cdots\ge F_{r+2},\qquad
 d=1+\ell_{r-1}+\ell_{r-3}+\cdots\ge F_{r+1}.
\]
Since $n\ge m+d$, both inequalities follow.

Conversely, take the minimum lengths for the first $r$ blocks,
alternating the types so that block $r$ has type $A$. Increase
$\ell_r$ by $m-F_{r+2}$. This leaves $d=F_{r+1}<m$ and permits a
final $B$ block of length $m-d$. Apply the unit realization of
Theorem~\ref{thm:blocks} and append zero columns if necessary.
\end{proof}

In Figure~\ref{fig:scan}, the successive values of $(\mu,\nu)$
are $(1,1)$, $(2,1)$, $(2,3)$ and $(5,3)$. The instance attains
both dimension thresholds in Corollary~\ref{cor:fibonacci} for $r=3$.

\section{Sharper bounds for square instances}

Assume $n=m\ge2$, counting zero rows and columns. By
Corollary~\ref{cor:jobs}, no individual square instance attains
$2-1/m$. This does not by itself bound the supremum away from
$2-1/m$. We first derive an explicit gap for each fixed $m$ and
then establish exact ratios. We use the selections and reverse
order of Section~\ref{sec:proof} for an arbitrary dense schedule.

\subsection{A quantitative gap}

Two effects can reduce the makespan below the general bound.
First, the total $T+x$ used in the proof can fall short of the
capacity $m\beta$. Second, a vertex may work on $K_v$ and then on
$\opp_v$ in reverse order. Lemma~\ref{lem:order} excludes this
order at equality. Each such pair of intervals gives a positive
contribution to the remainder of Lemma~\ref{lem:increment}. When
the two sides of the graph have the same size, counting the
vertices shared by two matchings bounds the combined effect from
below.

\begin{theorem}\label{thm:square}
For $n=m\ge3$, every dense schedule satisfies
\[
       \frac{\Cmax}{\Copt}\le\frac{\Cmax}{\beta}
       \le 2-\frac{1}{\,m-(m-1)^2/m^3\,}<2-\frac1m .
\]
\end{theorem}
\begin{proof}
Suppose $S>0$, since otherwise $\Cmax=\beta$. Fix $A,B$ and
write $\delta=m\beta-x-T\ge0$, using $T+x\le P\le m\beta$.
To measure the second effect, weight a pair of intervals by
the product of their lengths. For each $v\notin\{\mi,\jo\}$ let
\[
 I_v=\sum_{\substack{s,t\in\slc,\ s\prec t\\
                     s\subseteq K_v,\ t\subseteq\opp_v\\
                     v\text{ busy on both }s,t}} h_sh_t .
\]
For a fixed $s$ in this sum, the corresponding $h_t$ sum to
$Z_v$ immediately before $s$. For such a busy vertex each of the four denominator
factors in \eqref{eq:margin}, including $U_v+h_s$, is at most
$\beta$. Since $D_v-Y_v\ge x$, we obtain
$\rho_v(s)\ge h_s x Z_v/\beta^4$. Substitution into the middle
inequality of \eqref{eq:terminal} gives
\[
       m-\frac{\beta}{x}\ge
       \frac{\delta}{\beta}+\frac{x}{\beta^3}\sum_{v\notin\{\mi,\jo\}} I_v .
\]

Consider $s\in\slc_A$ and $t\in\slc_B$. If $s\prec t$, at least
$r_s+r_t-m$ jobs are busy on both intervals, and each contributes
$h_sh_t$ to its $I_v$. If $t\prec s$, the same count applies to
machines. Neither distinguished vertex is busy on both intervals.
The equal dimensions allow the same lower bound in both orders.
Summing over all pairs, including those with a negative lower
bound, yields
\[
 \sum_{v\notin\{\mi,\jo\}} I_v
 \ge\sum_{s\in\slc_A,\,t\in\slc_B} h_sh_t(r_s+r_t-m)
 =S(T-mS)=S\bigl((m-1)x-\delta\bigr).
\]
Here $|A|=|B|=S$, $T=m\beta-x-\delta$ and $S=\beta-x$.
Substituting this estimate and setting $y=x/\beta$ gives
\[
 m-\frac1y\ge
 \bigl(1-y(1-y)\bigr)\frac{\delta}{\beta}+(m-1)y^2(1-y).
\]
The coefficient of $\delta/\beta$ is positive. By
Theorem~\ref{thm:main}, $y\ge1/m$. If $y\ge1/(m-1)$, then
$m-1/y\ge1$. Otherwise $1/m\le y<1/(m-1)\le1/2$, on which
$y^2(1-y)$ is increasing. In either case,
$m-1/y\ge(m-1)^2/m^3$. The result follows from
$\Cmax/\beta=2-y$.
\end{proof}

\subsection{Equal nonzero processing times}

With a common processing time, scaling gives unit operations.
Bipartite edge coloring yields an optimal schedule
\citep{GabowKariv1982}. For the greedy bound, integrality leaves only
the case $\beta=m$ and $x=1$ after scaling. The workload
inequality would then force the graph to be complete bipartite,
and the first and last slots would give at least two units of
overlap at the distinguished vertices.

\begin{lemma}\label{lem:unit}
For square instances of order $m\ge2$ with all nonzero processing
times equal, the exact worst-case ratio is $2-1/(m-1)$.
\end{lemma}
\begin{proof}
Scale the common processing time to one. All start and completion
times are integral by induction on the decision epochs. Thus
$x=2\beta-\Cmax$ is a positive integer. If $\beta\le m-1$, then
$x\ge1\ge\beta/(m-1)$. Otherwise $\beta=m$. Suppose $x=1$.
By the workload inequality and $P\le m\beta$, we have $P=m^2$, so the
operation graph is complete bipartite. Every maximal matching in
the first slot is then perfect. Both distinguished vertices are
busy in the first slot and in the last slot. These slots are
distinct since $\Cmax=2m-1>1$. Thus the two vertices are simultaneously busy for at least two units, giving
$\Cmax\le L_{\mi}+p_{\jo}-2\le2\beta-2$, contradicting $x=1$.
Hence $x\ge2\ge\beta/(m-1)$. In both cases
$\Cmax/\Copt\le2-x/\beta\le2-1/(m-1)$.

For the matching lower bound, index both sides by $0,\ldots,m-1$.
Set $p_{ii}=0$ and $p_{ij}=1$ for $i\ne j$. Write $b_0=m-1$.
On the indices $1,\ldots,b_0$, schedule the $b_0-1$ nonzero cyclic
shifts modulo $b_0$. The only unmatched vertices in each slot are
machine 0 and job 0, which are nonadjacent. Next schedule
$O_{0s}$ and $O_{s0}$ simultaneously for $s=1,\ldots,b_0$ in
successive slots. All remaining edges in this phase are incident
to machine 0 or job 0, so the schedule is dense. Its makespan is
$2b_0-1$. The nonzero cyclic shifts on all $m$ indices give
$\Copt=\beta=b_0$.
\end{proof}

\subsection{Arbitrary processing times through order nine}

For arbitrary processing times, $x$ need not be integral. We
therefore track which vertices are matched. A machine that works
throughout $B$ can work for at most $x$ time units on $A$. When
several such machines are idle together on $A$, density forces
their partners from previously scanned intervals to be busy.
The resulting count is strong enough to recover the exact ratio
through order nine.

\begin{theorem}\label{thm:small}
For $2\le m\le9$, $R_{m,m}=2-1/(m-1)$.
\end{theorem}
\begin{proof}
The lower bound follows from Lemma~\ref{lem:unit}. For $m=2$,
partition the edges into diagonal and off-diagonal edges. The edges
of each class are disjoint, and every edge of one class intersects
every edge of the other. A dense schedule therefore starts all
operations of one nonempty class simultaneously and processes the
other class, if present, immediately after the first class completes.
When both classes are nonempty, their longest operations share an endpoint, so
$\Cmax=\beta$. The same equality holds if only one class is nonempty.

Let $3\le m\le9$. Since $S+x=\beta$, it suffices to prove
$S\le(m-2)x$, or equivalently $x\ge\beta/(m-1)$. Assume $S>0$, select
$A,B$ as in Section~\ref{sec:selection}, and transpose if necessary
so that the first interval in reverse order belongs to $\slc_A$.
In the remainder of the proof, all references to order use $\prec$.

\emph{Machines busy throughout $B$.}
Let $H$ consist of the machines other than $\mi$ that are busy
throughout $B$, and set $r=|H|$. Every machine processing $\jo$
on an $A$ interval preceding the first $B$ interval belongs to
$H$, by Lemma~\ref{lem:coverage}. Thus $r\ge1$. Since $\mi$ is
busy and $\jo$ is idle on $B$, we also have $r\le m-2$.
Each machine in $H$ is busy for at most $\beta-S=x$ units on $A$.
Let $A_0$ be the union of the $A$ intervals on which all of $H$ is
idle. Then
\begin{equation}\label{eq:gaplength}
                            |A_0|\ge S-rx .
\end{equation}
If $A_0$ is empty, $S\le rx\le(m-2)x$. Otherwise let $s$ be
its first elementary interval. The first $B$ interval precedes $s$.

\emph{Jobs forced to be busy on $A_0$.}
Set $D=H\cup\{\mi\}$. Let $Q$ be the union of the jobs processed
by machines in $D$ over \emph{all} $B$ intervals preceding $s$,
and write $\ell=|Q|$. On every interval in $A_0$ all machines of
$D$ are idle. Lemma~\ref{lem:coverage} therefore forces every job
in $Q$ to be busy there. Job $\jo$ is also busy there and is not
in $Q$. The $r+1$ machines in $D$ have distinct partners on the first
$B$ interval. On $s$, the $\ell+1$ jobs in $Q\cup\{\jo\}$ can
use only the $m-r-1$ machines outside $D$. Hence
\begin{equation}\label{eq:counts}
                   r+1\le\ell\le m-r-2 .
\end{equation}
In particular $m\ge2r+3$. Each job in $Q$ is busy on $B$ for at
most $\beta-|A_0|\le(r+1)x$ time units.

For $s\prec t$ with $t\in\slc_B$, let $z_t$ be the number of jobs
in $Q$ idle on $t$. Those jobs and $\jo$ have $z_t+1$ distinct
partners on $s$, all outside $D$. These machines must be busy
on $t$ by Lemma~\ref{lem:coverage}. Together with $D$, this gives
at least $r+z_t+2$ busy machines, whereas at least $z_t+1$ jobs
are idle. Consequently
\begin{equation}\label{eq:z}
                         m\ge r+2z_t+3 .
\end{equation}
Figure~\ref{fig:six} illustrates the count for $r=z_t=1$.

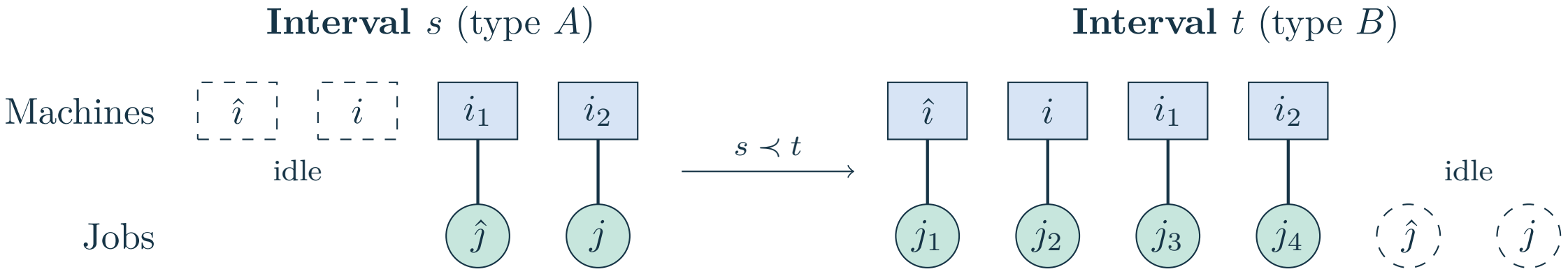
\begin{figure}[!htb]
\centering
\begin{adjustbox}{max width=.9\linewidth}
\begin{tikzpicture}[x=.99cm,y=.94cm,font=\small,text=ink,
   mac/.style={draw=ink,fill=sky,minimum width=7.5mm,minimum height=5.4mm,inner sep=0pt},
   jb/.style={circle,draw=ink,fill=sea,minimum size=6mm,inner sep=0pt},
   off/.style={fill=white,dashed}]
\node at (1.85,2.25){\textbf{Interval $s$} (type $A$)};
\node at (9.55,2.25){\textbf{Interval $t$} (type $B$)};
\node[anchor=east] at (-.65,1.38){Machines};
\node[anchor=east] at (-.65,.12){Jobs};
\foreach \x/\z in {0/$\hat{\imath}$,1.15/$i$}{
   \node[mac,off] at (\x,1.38){\z};}
\node[font=\scriptsize] at (.575,.78){idle};
\foreach \x/\z/\j in {2.3/$i_1$/$\hat{\jmath}$,3.45/$i_2$/$j$}{
  \draw[ink,thick] (\x,.12)--(\x,1.38);
  \node[mac] at (\x,1.38){\z};\node[jb] at (\x,.12){\j};}
\draw[->,ink] (4.25,.77)--(5.9,.77) node[midway,above,font=\scriptsize]{$s\prec t$};
\foreach \x/\z/\j in {6.6/$\hat{\imath}$/$j_1$,7.75/$i$/$j_2$,8.9/$i_1$/$j_3$,10.05/$i_2$/$j_4$}{
  \draw[ink,thick] (\x,.12)--(\x,1.38);
  \node[mac] at (\x,1.38){\z};\node[jb] at (\x,.12){\j};}
\node[jb,off] at (11.2,.12){$\hat{\jmath}$};
\node[jb,off] at (12.35,.12){$j$};
\node[font=\scriptsize] at (11.775,.78){idle};
\end{tikzpicture}
\end{adjustbox}
\caption{Counting the jobs required for $H=\{i\}$ and one idle job
$j\in Q$ on $t$. The partners $i_1,i_2$ of $\jo,j$ on $s$ must be
busy on $t$. The four busy machines require four distinct jobs
in addition to the two idle jobs. Only the edges needed for this
count are shown.}
\label{fig:six}
\end{figure}

Let $z$ be the maximum of the $z_t$, with $z=0$ if no $B$ interval
follows $s$. Every $B$ interval preceding $s$ has at least $r+1$
busy jobs in $Q$, and every subsequent one has at least $\ell-z$.
Writing $d=\min\{r+1,\ell-z\}$ and summing the processing of $Q$
on $B$ yields
\[
                         dS\le\ell(r+1)x .
\]

If $d=r+1$, then $S\le\ell x\le(m-2)x$. Otherwise
$z\ge1$ and $\ell\le r+z$. Equations~\eqref{eq:counts}
and~\eqref{eq:z} imply $r\le3$ and $z\le2$.
If $z=1$, then $\ell=r+1$, $d=r$ and $m\ge r+5$.
Thus $(r+1)^2/r=r+2+1/r\le m-2$, as required.
If $z=2$, then $m\ge r+7$, so $r\le2$. When $\ell=r+2$,
we have $d=r$ and
$(r+2)(r+1)/r=r+3+2/r\le m-2$.
For $\ell=r+1$ the count can be too weak because two of the
jobs in $Q$ may be idle simultaneously. The remaining cases are
\begin{equation}\label{eq:exceptions}
  z=2,\qquad\ell=r+1,\qquad (m,r)\in\{(8,1),(9,1),(9,2)\}.
\end{equation}

\emph{A weighted count for the three remaining cases.}
Let $G_0=Q\cup\{\jo\}$ and let $F$ consist of the $r+2$ machines
matched to $G_0$ on $s$. The sets $F$ and $D$ are disjoint.
Fix a $B$ interval $t$ following $s$ with $z_t=2$. Exactly three
jobs in $G_0$ are idle on $t$. Their partners on $s$ give three
busy machines in $F$ on $t$, in addition to all $r+1$ machines
in $D$.

The jobs of $Q$ alone no longer give a sufficient lower bound
on the processing in $B$. We include the machines of $F$ because
each idle job in $G_0$ forces one of these machines to be busy.
To use their load bounds we also need to know how much they work
on $A_0$.

We claim that at least $r+1$ machines in $F$ are busy on every
elementary interval $a_0$ of $A_0$. There are two possible orders.
\begin{itemize}[leftmargin=*,itemsep=3pt]
\item If $a_0\prec t$, the three jobs of $G_0$ idle on $t$ have three
distinct partners on $a_0$ outside $D$, all busy on $t$.
At most $m-3\le6$ machines are busy on $t$, including all of $D$
and at least three members of $F$. Thus at most
$6-(r+1)-3=2-r$ of the three partners lie outside $F$.
At least $r+1$ lie in $F$.
\item If $t\prec a_0$, let $c$ be the number of machines in $F$
busy on $a_0$. At least $(r+1)+3-c$ machines busy on $t$ are
idle on $a_0$. Their distinct partners on $t$ must be busy on
$a_0$, and at most $|G_0|-3=r-1$ of those partners are in $G_0$.
In addition to all $r+2$ jobs in $G_0$, at least $5-c$ jobs
outside $G_0$ are therefore busy on $a_0$. The available machines
give
\[
        r+7-c\le m-(r+1)-(r+2-c)\le6-2r+c .
\]
It follows that $2c\ge3r+1$, hence $c\ge r+1$.
\end{itemize}

We now count jobs and machines together. When $z'$ jobs in $Q$
are idle on a $B$ interval following $s$, their partners and
the partner of $\jo$ on $s$ give $z'+1$ busy machines in $F$.
Since $2(z'+1)\ge3z'$ for $0\le z'\le2$, we assign weight~3
to each job in $Q$, weight~2 to each machine in $F$, and zero
to all other vertices. The sum of the
weights of the busy vertices is at least $5(r+1)$ throughout
$A_0$. On $B$ intervals preceding $s$, every job of $Q$ is busy,
giving weight at least $3(r+1)$. On an interval $b_1$ of $B$
following $s$, each of the $z_{b_1}+1$ idle jobs in $G_0$ forces
its partner on $s$ to be busy. Thus the busy weight is at least
\[
         3(r+1-z_{b_1})+2(z_{b_1}+1)\ge3(r+1),
\]
since $z_{b_1}\le2$. The total weight is $3(r+1)+2(r+2)=5r+7$
and each vertex has load at most $\beta$. Integrating the busy
weight over $A_0\cup B$ and using \eqref{eq:gaplength} gives
\[
    5(r+1)(S-rx)+3(r+1)S\le(5r+7)(S+x).
\]
Consequently
\[
 \frac{S}{x}\le\frac{5r(r+1)+5r+7}{3r+1}
       =\begin{cases}11/2 & r=1,\\[1pt]47/7 & r=2.\end{cases}
\]
For $r=1$ we have $11/2\le6\le m-2$, and for $(m,r)=(9,2)$
we have $47/7\le7=m-2$. Thus $S\le(m-2)x$
also holds in all three cases of \eqref{eq:exceptions}.
\end{proof}

\section{Conclusion}

We prove the Chen--Strusevich conjecture holds for every number of
machines. For $m$ machines and an unrestricted number of jobs,
the exact worst-case makespan ratio of dense schedules is $2-1/m$. 
Requiring a maximum-cardinality matching at every decision epoch
leaves this worst-case ratio unchanged. The improvement over two
is strict for each $m$.

The stronger bound $\Cmax/\beta\le2-\beta/P$ explains how the
distribution of the workload affects the guarantee. For a
schedule to approach twice the maximum load, the idle times of
the machine and job of a last operation must force a large
volume of work on other machine--job pairs. The potential
argument quantifies this volume. When $\Cmax>\beta$ and the
workload inequality is tight, $P=T+x$ and the potential is
constant for every admissible selection of idle intervals.
In particular, every remainder $\rho(s)$ in
Lemma~\ref{lem:increment} vanishes. These conditions force
the alternating blocks of
Theorem~\ref{thm:blocks}. In particular, $m+1$ jobs are necessary
and sufficient to attain the ratio $2-1/m$ when $m\ge2$.

For square instances of order $m\ge2$, the exact ratio is
$2-1/(m-1)$ for all $m$ if the positive processing times are
equal, and for $m\le9$ even if they differ. For $m\ge10$ and
arbitrary processing times, our bounds are
\(
  2-\frac1{m-1}\le R_{m,m}
      \le 2-\frac{1}{\,m-(m-1)^2/m^3\,}<2-\frac1m .
\)
It remains open whether unequal processing times can yield a
ratio greater than $2-1/(m-1)$ for any such $m$.

\section*{Acknowledgements}

\noindent\textbf{Author contributions}: 
Weitian Tong: Conceptualization, Formal analysis, Methodology, Validation, 
Writing -- original draft, Writing -- review \& editing.
Yao Xu: Formal analysis, Methodology, Validation, Writing -- review \& editing.
Jianming Dong: Validation, Supervision, Writing -- review \& editing. 

\vspace{1pt}
\noindent\textbf{Declaration of generative AI usage}:
The author used OpenAI's ChatGPT and Codex to assist in developing and checking mathematical arguments, preparing the Lean and Python code, revising the text. 
The author takes responsibility for the content of the published article.

\vspace{1pt}
\noindent\textbf{Declarations of interest}: None

\vspace{1pt}
\noindent\textbf{Data statement}: 
No real-world data were used in this study.
The main approximation guarantee and its tightness were formally
verified using Lean~4.19.0. The Lean proof files and the Python
scripts used for the computational verification are available
from the corresponding author upon request.

\bibliographystyle{apa-nolinks}
\bibliography{references}

\end{document}